\documentclass{article}

\usepackage[dblblindworkshop,final]{neurips_2026}

\usepackage[utf8]{inputenc} 
\usepackage[T1]{fontenc}    
\usepackage{hyperref}       
\usepackage{url}            
\usepackage{booktabs}       
\usepackage{amsfonts}       
\usepackage{nicefrac}       
\usepackage{microtype}      
\usepackage{xcolor}         
\usepackage{amsmath}
\usepackage{graphicx}
\usepackage{bm}
\usepackage{comment}
\usepackage{multirow}
\title{Data-Efficient Control for Office Buildings with Generalized Model-based MPC}
\workshoptitle{The Smart Buildings Challenge}

\author{%
  Felix Koch \\
  University of Applied Sciences Rosenheim\\
  Karlsruhe Institute of Technology\\
  \texttt{felix.koch@th-rosenheim.de} \\
  \And
  Fabian Raisch \\
  University of Applied Sciences Rosenheim\\
  Technical University of Munich\\
  \texttt{fabian.raisch@th-rosenheim.de} \\
  \And
  Benjamin Schäfer \\
  Karlsruhe Institute of Technology\\
  \texttt{benjamin.schaefer@kit.edu} \\
  \And
  Benjamin Tischler \\
  University of Applied Sciences Rosenheim\\
  \texttt{benjamin.tischler@th-rosenheim.de} \\
}

\begin{document}

\maketitle

\begin{abstract}

A Generalized Model (GM) is pretrained on a wide variety of source buildings and requires minimal building expertise and data availability to enable advanced MPC control in target buildings. However, the MPC effectiveness was only tested in restricted building simulations with partially simplified physical properties. This work extends the idea of GM-based MPC to simulated complex multi-zone office buildings, on average yielding at least 51.6\% lower overall costs (combination of thermal discomfort, energy usage, CO$_2$ emissions) than PID-controlled baselines. 
  
\end{abstract}

\section{Introduction}

In the United States, office buildings are the largest type of commercial building that consumes energy, accounting for approximately 16\% of commercial building energy consumption and 19\% of commercial energy expenditures~\cite{eia2022cbecs}. A broad adoption of advanced building controls could reduce the energy consumption of commercial buildings in the United States by an estimated 29\%~\cite{fernandez2017impacts}, making intelligent and energy-efficient thermal behavior control a key lever to reduce both energy costs and emissions. Model predictive control (MPC) is a promising approach for intelligent, energy-efficient building control~\cite {afram2014theory, drgona2020all, killian2016ten, oldewurtel2012use}, and it has been demonstrated in both simulation and real-world operation~\cite{stoffel2024reallife, stoffel2023evaluation}. However, MPC requires a model of the respective building to predict its
thermal response; developing such a model is widely regarded as the main obstacle to practical deployment~\cite{drgona2020all, killian2016ten}: physics-based models require substantial expert knowledge and building information \cite{raisch2026neural}, while data-driven models require large amounts of operational data that sufficiently capture relevant dynamics~\cite{stoffel2024reallife, RAISCH2026116868}.
Generalized Models (GM) for buildings have the potential to skip both: they offer the ability to serve as a model for an unknown building with minimal to no data requirements in the target \cite{dai2026towardafmforbuildings, koch2026thermalgems, raisch2025gentl}. GMs are trained on a large number of buildings (called source buildings) with varying envelope parameters, different weather conditions, occupancies, and multiple operating states. So far, GMs were mainly tested for prediction accuracy only \cite{koch2026thermalgems}. Recently, Raisch et al. \cite{raisch2026veryexciting} applied GMs for the downstream task of MPC. They showed that the use of excitation strategies in the sources enable a zero-shot control performance in the targets outperforming restrictive baselines and an online linear MPC (best MPC approach of \cite{stoffel2024reallife}). However, \cite{raisch2026veryexciting} only evaluated simulated single-zone residential buildings with an idealized heating source and ventilation systems.
In this work, we apply the idea of GM-based MPC in the scope of the Smart Buildings Challenge \cite{goldfeder2026smartbuildings}. We show that the effectiveness of GM-based MPC is not restricted to simplified residential buildings but is also transferable to more complex multi-zone office buildings.

\section{The Smart Buildings Challenge}
\label{smrt_challange}

\textbf{Problem Setting.} It is the task to design a control policy that operates the heating, ventilation, and air conditioning (HVAC) system of a given unknown office building to minimize the cumulative operating regret. The floor plan, number of zones with their adjacencies, number of air handling units (AHUs), thermal properties, building envelope, and the weather conditions of the test buildings are not known in advance. At the beginning of the runtime, the controller receives metadata about the building (floor plan, zone-to-AHU assignment, occupancy schedule). During operation, every 5 minutes, observations of the current zone air temperatures, AHU and hot water sensor readings, the outdoor temperature, and the building occupancy are provided to the controller. The policy can control the AHU on/off signal (discrete) together with the supply air temperature, static pressure, and recirculation fraction; for the hot-water system, an on/off signal (discrete), the supply-water temperature, and the pump differential pressure; and for the variable air volume (VAV) box (one per zone), a damper and a reheat-valve position.  
The cumulative operating regret $J$ is the weighted sum of the thermal discomfort $D$, energy cost $E$, and CO$_2$ emissions $C$, as given in Equation~\ref{eq:regret}. 

\begin{equation}
  J = \sum_{t=1}^{T} \left( w_\mathrm{p} D_t + w_\mathrm{e} E_t + w_\mathrm{c} C_t \right),
  \quad \text{with} \quad w_\mathrm{p} = 0.6, \; w_\mathrm{e} = w_\mathrm{c} = 0.2
  \label{eq:regret}
\end{equation}

Discomfort is counted only while a zone is occupied, and the term grows linearly for comfort deviations up to 5 Kelvin outside the comfort band and quadratically beyond. 

\textbf{The Challenge:} The test set contains 30 hidden scenarios: 6 unseen buildings with a variable number of zones $\times$ 5 unseen weather stations. Each scenario is tested for 30 days. The goal is to minimize the overall regret averaged across all scenarios in the test set. The challenge also provides a known development set of 30 scenarios with again 6 buildings in 5 weather stations (Atlanta, Denver, Fairbanks, Phoenix and Singapore) and a weather file for Minneapolis. It is possible to generate other scenarios via the smart building control suite \cite{goldfeder2025sbcontrolsuite} that can be used for a pretraining phase.

\section{Our Approach - Generalized Model-Based MPC}
\label{sec:excitations}

This work follows a model-based MPC approach. For modeling a test/target building, we use a pretrained generalized model similar to that of Raisch et al. \cite{raisch2026veryexciting}. To this end, we simulate 33 different source buildings for 1 year to pretrain the generalized model. We train the GM across all zones to predict each zone's temperature trajectory individually, as in \cite{koch2026thermalgems}.

\textbf{State-Exploration for Source Buildings.}
Koch et al. \cite{koch2026buildyn} have shown that insufficient state exploration with respect to control actions can lead to inaccurate action-response predictions of GMs, which may ultimately make GMs ineffective as an MPC model \cite{raisch2026veryexciting}. To cope with this issue and to enable better extrapolation, we employ a ramp excitation strategy as recommended in \cite{raisch2026veryexciting}. All continuous actuators are excited independently of each other:
\begin{enumerate}
    \item \textbf{Ramp excitations:} each actuator alternates between its minimum and maximum, holding the extremes for 1 to 8 steps and then ramping linearly to the other extreme following \cite{raisch2026veryexciting}. This is also employed with longer ramp phases (16 to 32 steps) as a slow ramp to cover different states for high-inertia buildings. 
    \item \textbf{Operating-regime blocks:} the plant setpoints (AHU and hot-water system) are held at uniformly drawn levels for 6 to 24 hours while the zone actuators continue with fast ramps.
    \item \textbf{Free-floating periods:} all AHUs and the hot-water pump are switched off for 6 to 60 hours, followed by excitation, so that the GM observes the cool-down or heat-up of an unconditioned building and its subsequent recovery.
    Outside free-floating periods, every AHU and the pump are switched off for short intervals of 10 to 180 minutes after on-periods of 2 to 24 hours.
\end{enumerate}

\begin{figure}[]
    \centering
    \includegraphics[scale=0.75]{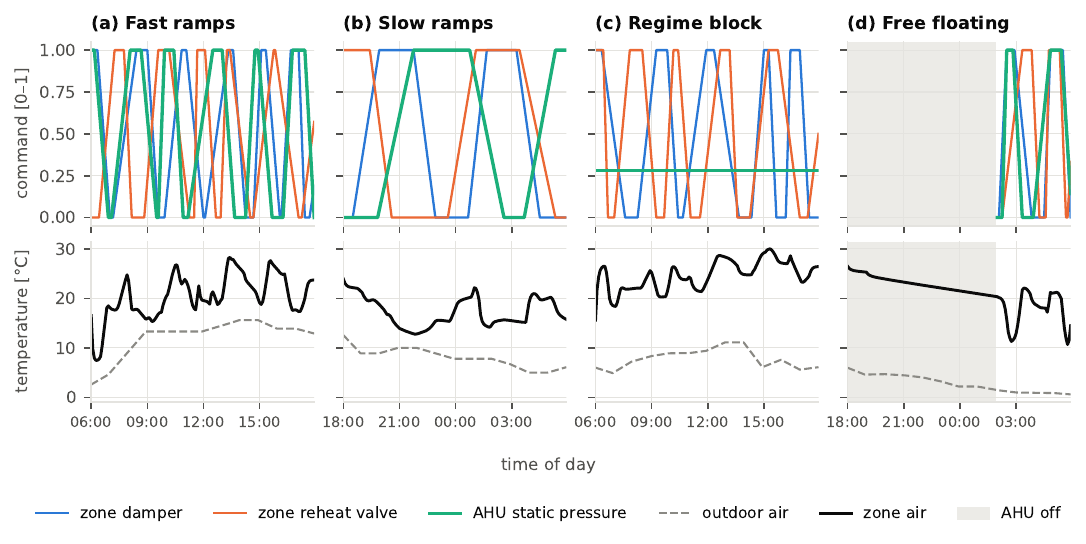}
    \caption{Different probing types for one zone of a source building (Denver, March) and its serving AHU. Top: commanded action damper, zone reheat valve, and AHU static pressure (normalized; grey: AHU off). Bottom: resulting zone air and outdoor air temperature.}
    \label{fig:ansatzes}
\end{figure}

The one-year source simulations are divided into segments of 1 to 5 days with variable excitation type (1-- 3) at random (fast ramps 35\%, slow ramps
25\%, regime blocks 20\%, free-floating 20\%). Figure~\ref{fig:ansatzes} shows an example for each excitation schema with the corresponding impact on the mean indoor temperature.
To cover climatic conditions beyond the available weather data, we distribute the source buildings across all six weather stations and shift the recorded outdoor temperatures by $\{0, \pm4, \pm8\}$\, Kelvin.

\textbf{MPC Formulation.}
Once the GM is pretrained, we employ it via zero-shot in an MPC loop in the target/test building. Equation~\ref{eq:mpcformulation} shows a simplified version of the MPC optimization formulation with additional details in Appendix~\ref{ap:mpc}.

\begin{equation}
\label{eq:mpcformulation}
\min_{\mathbf{u}_{t+1:t+H}} \;
\sum_{j=1}^{H} J^{\mathrm{comf}}_{t+j} + J^{\mathrm{en}}_{t+j}
+ \lambda_{\Delta} \lVert \Delta \mathbf{u} \rVert_2^2,
\text{ s.t.: }
\hat{\mathbf{T}}_{t+1:t+H} = f_{\theta}\big(\mathbf{x}_{t-L+1:t},\, \mathbf{u}_{t+1:t+H},  \mathbf{d}_{t+1:t+H})
\end{equation}

At each control step $t$, the MPC controller optimizes the future control trajectory $\bm{u}$ over a horizon of $H$ steps. The control inputs $\bm{u}$ include zone dampers and reheat valves, plus the supply-air temperature, static pressure, and each AHU's recirculation setpoints. The MPC optimization relies on the building model $f_\theta$ that predicts the zone temperatures $\bm{\hat{T}}$ based on the last $L$ measured states $\bm{x}$ and the future controls $\bm{u}$ and disturbances $\bm{d}$. For $f_\theta$, we employ the pretrained generalized model via zero-shot. $J^{\mathrm{comf}}$ penalizes comfort violations, and $J^{\mathrm{en}}$ penalizes the use of control inputs as respect for energy use.

\section{Experimental Setup}

For evaluation, we additionally use the development set to report performance, as the test set is blind and therefore not useful for insights except for overall performance. For training the GMs, we use newly generated buildings, however, with the weather data from the development set. To avoid any data leakage due to the weather conditions, we use a leave-one-out approach: given a weather file, we train a GM on simulations from all weather files except for the selected one. This can be done for all weather files in the development set to get an unbiased GM each time, yielding representative results in the downstream MPC application.

\textbf{Baslines.}
We compare our approach with baselines provided by Goldfeder et al. \cite{goldfeder2026smartbuildings} as part of the Smart Buildings Challenge. These include (1) Bang-bang: switches AHU on when a zone temperature leaves the comfort band, (2) Fixed setpoint, (3) PID: PID controller per AHU with its zones' temperature mean, and (4) PID-W: a PID controller extended by economizer recirculation, proportional reheat, and a demand-based hot-water temperature reset.

\section{Results}

Table~\ref{tab:loso_scores} lists the normalized cumulative regrets of the given baselines (left) and our generalized model-MPC approach (right) with different guardrails applied. The guardrails complement the MPC loop with additional rule-based controls motivated by patterns in the training data (see Appendix Section~\ref{ap:gr}). Higher guardrails indicate more rule-based interventions. We observe that even with only minor guardrails (L0), our GM-MPC approach beats all of the baselines in every climate. Additionally, we see an overall trend that adding guardrails complementary to the GM-MPC approach yields lower regrets and thus better performance on average.

\begin{table}[t]
\centering
\caption{Mean regret per step on the development set (lower is better). The blind test set measures the performance on never-seen buildings from the Smart Buildings Challenge.}
\label{tab:loso_scores}
\begin{tabular}{l|rrrr|rrrr}
\toprule
\multirow{2}{*}{Station} & \multicolumn{4}{c}{Baselines} & \multicolumn{4}{c}{\textbf{GM-MPC (ours)}} \\
\cmidrule(lr){2-5} \cmidrule(lr){6-9}
 & Bang-bang & Fixed & PID & PID-W & L0 & L1 & L2 & L3 \\
\midrule
Atlanta & 0.2320 & 0.0331 & 0.0418 & 0.0301 & 0.0166 & 0.0139 & 0.0120 & \textbf{0.0101} \\
Denver & 0.1844 & 0.0768 & 0.0496 & 0.0373 & 0.0154 & 0.0166 & 0.0114 & \textbf{0.0092} \\
Fairbanks & 0.1999 & 0.0743 & 0.0755 & 0.0785 & 0.0622 & 0.0329 & 0.0322 & \textbf{0.0278} \\
Phoenix & 0.2378 & 0.1202 & 0.0950 & 0.0781 & 0.0166 & 0.0135 & 0.0132 & \textbf{0.0105} \\
Singapore & 0.2719 & 0.0252 & 0.0750 & 0.0466 & 0.0098 & 0.0083 & 0.0088 & \textbf{0.0071} \\
\midrule
Overall & 0.2252 & 0.0659 & 0.0674 & 0.0541 & 0.0241 & 0.0170 & 0.0155 & \textbf{0.0130} \\
\midrule
Test (blind) & 0.2109 & 0.0694 & 0.0672 & 0.0640 & 0.0316 & 0.0208 & 0.0197 & \textbf{0.0161} \\
\bottomrule
\end{tabular}
\end{table}

\begin{figure}[]
    \centering
    \includegraphics[scale=0.75]{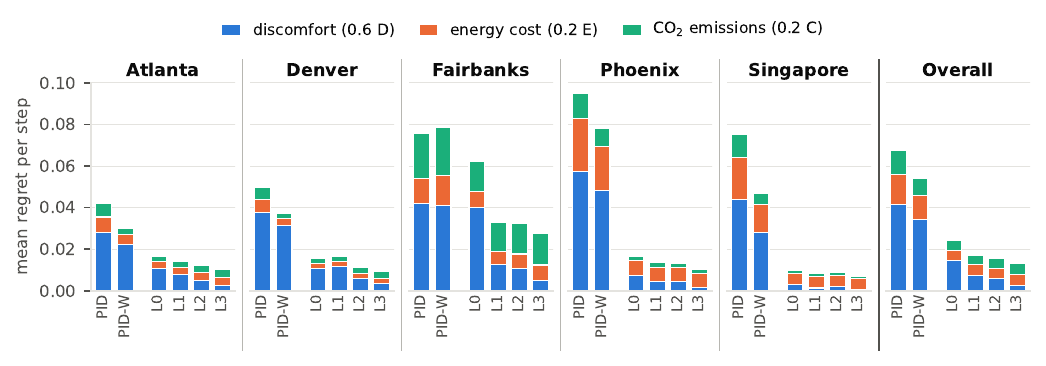}
    \caption{Breakdown of the proportions of the thermal discomfort, energy usage, and CO$_2$ emissions contributing to the total regret. Lower overall regret is better.}
    \label{fig:costs}
\end{figure}

Figure~\ref{fig:costs} visualizes the proportion each cost factor contributes towards the mean regret of the GM-based MPC approaches with different guardrails compared to the PID and PID-W baselines. Fairbanks has the coldest temperatures, and Phoenix, with some of the hottest temperatures, tend to have higher discomfort, energy, and CO$_2$ costs compared to the other three stations. Across stations, the figure shows that, in addition to simply reducing thermal discomfort, the GM-based MPC approach also reduces the energy cost and CO$_2$ emissions in most cases.

\begin{figure}[]
    \centering
    \includegraphics[scale=0.75]{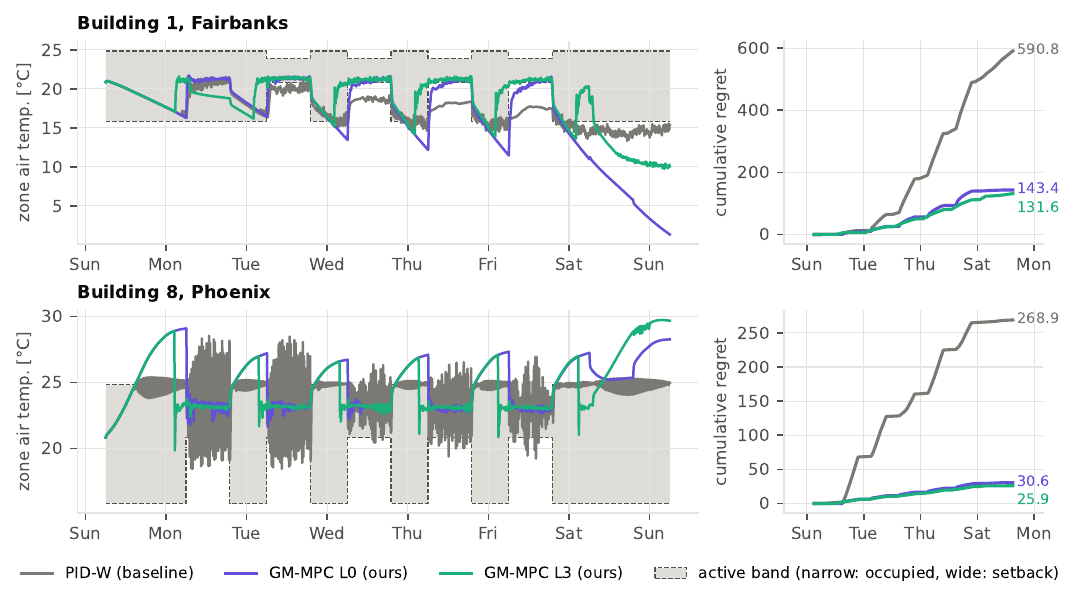}
    \caption{Zone air temperatures during the first week of two development scenarios for the PID-W baseline, GM-MPC with minimal guardrails (L0), and GM-MPC with full guardrails (L3). Left: mean over all zones (line) together with the active band. Right: cumulative regret over the same week (lower is better). Notably, comfort violations are not punished when no occupancies are present.}
    \label{fig:trajectories}
\end{figure}

Figure~\ref{fig:trajectories} shows the trajectories of one baseline approach and one of our GM-MPC approaches with both no and all guardrails. It can be observed that (1) the GM-MPC approach stays more consistently in the comfort range and (2) the baseline approach is much more unstable than our approach, eventually leading to more energy costs.

\section{Limitations}
\label{ap:lim}

The main limitation of this work stems from the computational constraints under which the model was designed and pretrained. The choice of architecture, the relatively short lookback window, and the short forecast horizon were necessary due to the time limits imposed on each optimization step in the Smart Building Challenge \cite{goldfeder2026smartbuildings}. Larger models, longer horizons, and more frequent optimization updates (every 5 instead of every 10 minutes) exceeded these limits and were therefore not considered.\\
In addition, our results could likely be improved by incorporating further guardrails based on rule-based and static factors. We deliberately did not tune schedules, add occupancy-specific warm-up phases, or exploit similar factors, since these seem largely identical between the development and test sets. Optimizing them would therefore amount to overfitting to the challenge setup rather than demonstrating real generalization capabilities of the methodological approach, which is the main goal of this paper.\\
Finally, we made a simplifying assumption in the multi-zone setting: each room was modeled independently, without any spatial information. Modeling inter-room interactions, or adding information about each room’s position within the building (for example, whether it has an exterior wall or a window), can lead to more accurate predictions and, in turn, better MPC performance. \\

\textbf{Future Work}
The most promising directions for future work lie in the pretraining of the model and in a suitable parametrization of the MPC formulation. Alternative model architectures and pretraining strategies may prove beneficial. In particular, the choice of excitation signals during pretraining appears to be important: in this work, we explicitly included the excitation schemes described in Section~\ref{sec:excitations}, since we had observed undesired extrapolation behavior in the model without them, as reported in \cite{koch2026buildyn}. Furthermore, it may be possible to accelerate the MPC optimization while retaining the accuracy of larger models by applying model-reduction techniques. Starting from a large generalized model, a limited amount of building-specific data could be used to prune the model parameters toward the target building, yielding a smaller model and thus faster optimization steps. To the best of our knowledge, such model-pruning approaches for large, generalized foundational models before the MPC implementation in this context has not yet been investigated in the literature. Finally, future work could address how to fine-tune and adapt the generalized model (GM) to new building behavior and weather patterns without losing the extrapolation safeguards that the explicit excitations provide.

\section{Conclusion}

This work showcases the potential of GM-based MPC for building control compared with reactive baseline methods, such as variations of PID controllers. Our experiments show that a well-excited generalized model can outperform all baselines on all 30 given building-climate combinations without any prior adaptations to unseen buildings. Based on the results, we can conclude that GM-based MPC as a method is not limited to single-zone buildings with an idealized heating source, as in \cite{raisch2026veryexciting}, but also applies to more complex office buildings with more detailed HVAC systems.

\bibliographystyle{unsrt}
\bibliography{refs}


\appendix

\section{Reproducibility}
We make sure that all experiments are reproducible by providing our code in a \href{https://github.com/felixmkoch/nips2026\_sbc}{GitHub} repository. The data generation process is based on \cite{goldfeder2025sbcontrolsuite}, which is already open-source. In addition, we make all model weights public such that a computationally costly re-training is not mandatory to reproduce our findings.

\section{Implementation Details}

\subsection{MPC Formulation}
\label{ap:mpc}

In the following, we provide the full MPC formulation:

\begin{align}
\min_{\mathbf{u},\,\mathbf{p}} \quad
  & \frac{1}{H}\sum_{j=1}^{H} J^{\mathrm{comf}}_{t+j} + J^{\mathrm{en}}_{t+j}
    + \lambda_{\Delta} \lVert \Delta\mathbf{u} \rVert_2^2
  \label{eq:mpcformulation-full} \\
\text{s.t.} \quad
  & \hat{T}_{v,t+1:t+H} = f_{\theta}\big(\mathbf{x}_{v,t-L+1:t},\, \mathbf{u}_{v, t+1:t+H},\, \mathbf{d}_{t+1:t+H}\big),
  \label{eq:mpc-model} \\
  & \mathbf{u}_{v, j} \in \mathcal{U}, \qquad \forall j \in [1, \dots, H_p], \qquad \forall v \in \mathcal{V}
  \nonumber
\end{align}
with the cost terms
\begin{align}
J^{\mathrm{comf}}_{t} &= \frac{1}{|\mathcal{V}|} \sum_{v\in\mathcal{V}} \lambda_c\, \phi_{v}(T_{v,t}), \quad \delta_{v,t} = \max\left(T_{v,t} - T^{\max},\, T^{\min} - T_{v,t}\right), \\
&\phi_{v}(T_{v,t}) =
  \begin{cases}
    0,                & \text{if $v$ is unoccupied at $t$ or } \delta_{v,t} \leq 0, \\
    \delta_{v,t}/5,     & \text{if } 0 < \delta_{v,t} \leq 5, \\
    1+ ((\delta_{v,t}-5)/5)^{2}, & \text{if } \delta_{v,t} > 5,
  \end{cases}
  \label{eq:mpc-deviation} \\
J^{\mathrm{en}}_{t} &= \frac{1}{|\mathcal{V}|} \sum_{v\in\mathcal{V}} \lambda_{e,u}\, u_{v,t}.
  \label{eq:mpc-energy}
\end{align}

In addition to Section~\ref{sec:excitations}, we introduce the zones $v$, element of all zones $\mathcal{V}$. The pretrained generalized model $f_\theta$, predicts each zone's temperature trajectory (Eq. \eqref{eq:mpc-model}) from its last $L$ states $\mathbf{x}_v$, the control inputs (here, also setpoints are treated as inputs), and the future disturbances $\mathbf{d}$. Zones are processed in parallel. The function $\phi(.)$ describes the cost model for the comfort costs, similar to the one used for evaluating the challenge (see Section~\ref{smrt_challange}). The energy term includes all control inputs with individual weights $\lambda_{e,u}$, such that it is rewarded when an input is not used.
The comfort weight is $\lambda_c = 0.6$ for the small comfort band and $\lambda_c = 0.05$ for the wider eco band. The smoothing weighting is $\lambda_\Delta = 0.002$. The horizon is $H = 12$ (1 h).
The bounds are enforced by a sigmoid reparameterization and the min by a smooth soft-min. The problem is solved by gradient descent (Adam \cite{kingma2014adam}) through the frozen model, warm-started from the previous solution, and re-solved every 10 minutes in receding-horizon fashion.

\subsection{Generalized Model}
\label{ap:gm}

For the generalized model, we use an architecture similar to \cite{raisch2026veryexciting}: a Multi-Layer Perceptron (MLP) with three hidden layers of 256 units each and ReLU activations. In contrast to~\cite{raisch2026veryexciting}, the model operates on the level of individual zones: a single set of weights is shared by every zone of every building, so that the model can be applied to buildings with an arbitrary number of zones and AHUs. Since the air temperature of a zone responds to the HVAC actions within minutes, we use a lookback of
$L = 12$ steps (1 hour) and a prediction horizon of $H = 12$ steps (1 hour).

\textbf{Inputs and outputs.}
For a zone $z$ served by AHU $k$, the input consists of three parts: (i) the past $L$ steps of 14 features: the zone air temperature, its damper and reheat-valve position, and its airflow setpoint; the mean air temperature of all zones served by AHU $k$; the supply-air temperature, static pressure, fan state, recirculation, and airflow of AHU $k$; the supply-water temperature and state of the hot-water system; the outdoor air temperature; and the building occupancy; (ii) the time of day and day of week (cyclically encoded) and the comfort-schedule flags at the current step only, since they are deterministic over the lookback; (iii) the future $H$ steps of 10 features that are either decided by the MPC or assumed known: the damper and reheat-valve position of the zone, the supply-air temperature, static pressure, fan state, and recirculation of AHU $k$, the supply-water temperature and state of the hot-water system, the outdoor air temperature, and the comfort-schedule flag. In total, the input has $12 \cdot 14 + 6 + 12 \cdot 10 = 294$ dimensions. The model outputs the change in the zone air temperature over the next $H$ steps relative to the last measured value. All input features are normalized with the mean and standard deviation of the training data.

\textbf{Training.}
Training samples are windows of length $L + H$ drawn at random from the time series of all zones of all source buildings (at most 32 randomly selected zones per building).
The model is trained with the mean squared error on the predicted temperature changes, using Adam~\cite{kingma2014adam} as the optimizer with a learning rate of 0.001, and a batch size of 4096 for 40 epochs of 2000 batches each. We select the checkpoint with the lowest mean absolute error in the held-out validation set. 

\subsection{Guardrails}
\label{ap:gr}

The MPC optimizes the zone dampers and reheat valves as well as the supply-air temperature, static pressure, and recirculation of each AHU; the remaining decisions are made by a rule layer. Its extent defines four guardrail levels, each extending the previous one. All levels use the same GM, MPC settings, and occupancy schedule (workdays, 06:00--19:00). 

\textbf{L0 (MPC only).} AHUs run only during scheduled occupancy. The hot-water system runs while an AHU runs and heating is plausible (outdoor temperature below 18°C, a zone near the lower comfort bound, or planned reheat). Discomfort is penalized only during occupancy.

\textbf{L1 (minimal operating logic).}
AHUs additionally start 2 h before occupancy (fixed warm-up). Outside occupancy, an AHU is switched on when one of its zones approaches the limits of the setback band from the metadata (about 16--25°C), and leaving this band is weakly penalized in the MPC cost.

\textbf{L2 (safety override).}
If a zone deviates by more than 3K from the active band, the MPC decision for this zone is overridden by full or no reheat and a damper opening proportional to the deviation. The setback band is relaxed to 10 to 32°C.

\textbf{L3 (optimal start and holidays).}
The fixed warm-up is replaced by an optimal start, whose lead time (0.5-- 4 h) follows from the zones' deficit to the comfort band and a warm-up rate learned online. During the warm-up, the MPC weights discomfort as if the building were occupied. Holidays are detected from the occupancy measurement: if no occupant has arrived 1 h after the scheduled start, the rest of the day is treated as unoccupied.



\end{document}